# Wall thickness and dipolar interactions control coercivity and remanence in arrays of amorphous $Ni_{80}B_{20}$ nanotubes

K. M. Rey[1], D. Richardson[2,3], F. M. F. Rhen[2,3] and D. R. Cornejo[1,*]

[1] Department of Materials Physics and Mechanics, Institute of Physics, University of São Paulo, São Paulo, Brazil

[2] Department of Physics and Energy and Materials and Surface Science Institute, University of Limerick, Limerick, Ireland

[3] Bernal Institute, University of Limerick, Limerick, Ireland

[*] Corresponding author: cornejo@usp.br

## Abstract

Arrays of amorphous $Ni_{80}B_{20}$ nanotubes, 20 μm long, with an outer diameter of 400 nm and wall thicknesses $t$ = 50–162 nm, were grown by electroless deposition in track-etched polycarbonate membranes. Angle-resolved hysteresis loops, remanence ($\Delta M$) curves and first-order reversal curves (FORC) were combined to separate the intrinsic reversal of the tubes from the effect of their magnetostatic interactions. The coercivity is lowest along the tube axis and decreases from 129 Oe for $t = 50$ nm to about 78 Oe for $t \geq 110$ nm, while the ratio $H_c(90°)/H_c(0°)$ rises from 1.19 to between 1.39 and 1.61 in the thicker-walled arrays. The axial relative remanence falls from 0.47 to 0.13, and the remanence anisotropy reverses: $m_r(0°) > m_r(90°)$ for $t = 50$ nm and $m_r(90°) > m_r(0°)$ for $t \geq 70$ nm. From the measured pore density and specific magnetization, the magnetic volume fraction of the arrays grows from 0.09 to 0.20 and the magnetization of the alloy from about 83 to 164 kA $m^{-1}$ with $t$, so that the mean dipolar field rises from about 50 to 210 Oe and overtakes the axial coercivity at the thickness where the remanence anisotropy reverses. $\Delta M$ curves are negative in all samples and, together with the FORC interaction distributions, reveal demagnetizing interactions that strengthen with $t$. For the measured magnetization, the vortex nucleation field of an isolated tube is below 20 Oe, an order of magnitude below the measured coercivity. Reversal is therefore controlled by domain-wall pinning at Ni-rich crystallites embedded in the amorphous matrix, and the dipolar field of the array assists it increasingly as the wall thickens. Wall thickness thus sets both the pinning-controlled coercivity and the interaction field of template-grown magnetic nanotubes.

**Keywords:** magnetic nanotubes; Ni–B alloys; electroless deposition; magnetization reversal; first-order reversal curves; dipolar interactions

# 1. Introduction

Magnetic nanotubes add a third geometric parameter to cylindrical nanowires: the ratio $\beta = r/R$ between the inner and outer radius. Because a tube has no magnetic core, the axial Bloch point that governs reversal in thick wires is absent, and the reversal mode, the switching field and the stray field all depend on $\beta$ [1–3]. Curvature also produces effective anisotropy and chiral terms that change the stability of domain walls in tubes [4, 5]. With the growth of three-dimensional and curvilinear nanomagnetism, tubes have become model systems for domain-wall devices, sensors and biomedical carriers, where a predictable switching field is a basic requirement [1, 4].

Analytical models describe the reversal of an isolated tube by coherent rotation or by nucleation and propagation of a transverse or a vortex domain wall [2, 3, 6, 7]. Since each mode has a distinct angular signature, the dependence of the coercivity on the angle $\theta$ between field and tube axis, $H_c(\theta)$, is the standard tool to identify it [6, 8, 9], and crossovers between modes have been calculated and observed as the geometry changes [9–11]. Measurements, however, are made on arrays. Recent studies combine angle-resolved magnetometry, FORC analysis, ferromagnetic resonance and micromagnetic simulations to separate single-object reversal from collective effects in arrays of tubes and of core/shell wires [12, 13]; arrays of thin oxide nanotubes, for instance, behave as weakly interacting systems, whereas arrays of metallic nanowires are dominated by dipolar interactions [12]. Magnetostatic interactions lower the coercivity of nanotube arrays [11] and can reorient the easy axis of arrays of nanocylinders; for tubes this reorientation is predicted to be inhibited as the wall becomes thinner [14]. Intrinsic and collective effects are thus entangled in $H_c(\theta)$, and few experiments vary the wall thickness at fixed outer diameter to separate them.

Electroless deposition in track-etched polycarbonate membranes produces continuous Ni-based nanotubes 20 μm long with an outer diameter of 400 nm, whose wall thickness is set by the deposition time [15–18]. With dimethylamine borane as reducing agent, boron co-deposits and its content is controlled by the pH of the bath. The as-deposited alloys are amorphous; Ni-rich compositions are ferromagnetic at room temperature, whereas B-rich ones are nearly non-magnetic [15], and low-temperature measurements reveal coexisting superparamagnetic and ferromagnetic contributions [19]. Electroless Ni–B tubes grown in mica templates show a granular, phase-segregated structure and, as isolated tubes with 45 nm walls, an almost isotropic response with coercivities of only 2–11 Oe [20, 21], and electroless NiCo–B tubes develop an azimuthal anisotropy that grows with wall thickness [22]. These soft, low-anisotropy alloys are therefore a stringent test for models developed for crystalline tubes. Beyond magnetism, nickel borides in hollow one-dimensional morphologies are also being explored as functional materials, for example as interlayers in lithium-metal batteries [23].

Here we study four arrays of $Ni_{80}B_{20}$ nanotubes with wall thicknesses of 50, 70, 110 and 162.5 nm and the same outer diameter. We show that ideal nucleation cannot account for the measured coercivity, that reversal is pinning-controlled, and that the magnetic volume fraction and magnetization of the arrays, obtained from the measured pore density and specific magnetization, link the decrease of the coercivity and the reversal of the remanence anisotropy to dipolar interactions.

# 2. Experimental

## 2.1. Samples

The nanotubes were grown at the University of Limerick following [15, 18]. Whatman Cyclopore track-etched polycarbonate membranes with 400 nm pores, 20 μm thick and with a pore density $n = 1.64 \times 10^{12}$ $m^{-2}$ [16] were sensitized in $SnCl_2$ and activated in $PdCl_2$ [16]. The porosity is therefore $P = n\pi R^2 \approx 0.21$. Deposition used a bath containing $NiSO_4$, dimethylamine borane as reducing agent, lactic acid and diammonium citrate as stabilizer, kept at pH 10 with NaOH and at 30 °C, which yields the composition $Ni_{80}B_{20}$ [15, 24]. No annealing was performed. Deposition times of 2.5, 5, 10 and 20 min produced the wall thicknesses listed in Table 1. The film that grows on the membrane faces was removed by mechanical polishing before the magnetic measurements, and the tubes remained embedded in the membrane.

**Table 1.** Geometry of the $Ni_{80}B_{20}$ nanotube arrays (outer diameter 400 nm, length ≈ 20 μm). $\beta = r/R$; $f = P(1 - \beta^2)$ is the magnetic volume fraction of the array, with $P = 0.21$.

| Sample | Deposition time (min) | Inner diameter (nm) | Wall thickness $t$ (nm) | $\beta$ | $1 - \beta^2$ | $f$ |
|---|---|---|---|---|---|---|
| NT-2.5 | 2.5 | 300 | 50 | 0.75 | 0.44 | 0.09 |
| NT-5 | 5 | 260 | 70 | 0.65 | 0.58 | 0.12 |
| NT-10 | 10 | 180 | 110 | 0.45 | 0.80 | 0.16 |
| NT-20 | 20 | 75 | 162.5 | 0.19 | 0.96 | 0.20 |

## 2.2. Structure

X-ray diffraction shows a broad amorphous halo and a single weak reflection at the position of fcc Ni (111), from which a lattice parameter of 3.49 ± 0.01 Å and a Scherrer crystallite size of about 25 nm are obtained [24]. Ni-rich crystallites are thus a minority phase embedded in an amorphous Ni–B matrix, in agreement with [15], where fcc Ni appears only after annealing above 300 °C. Scanning electron microscopy confirms continuous tubes with the nominal length and outer diameter (Fig. 1).

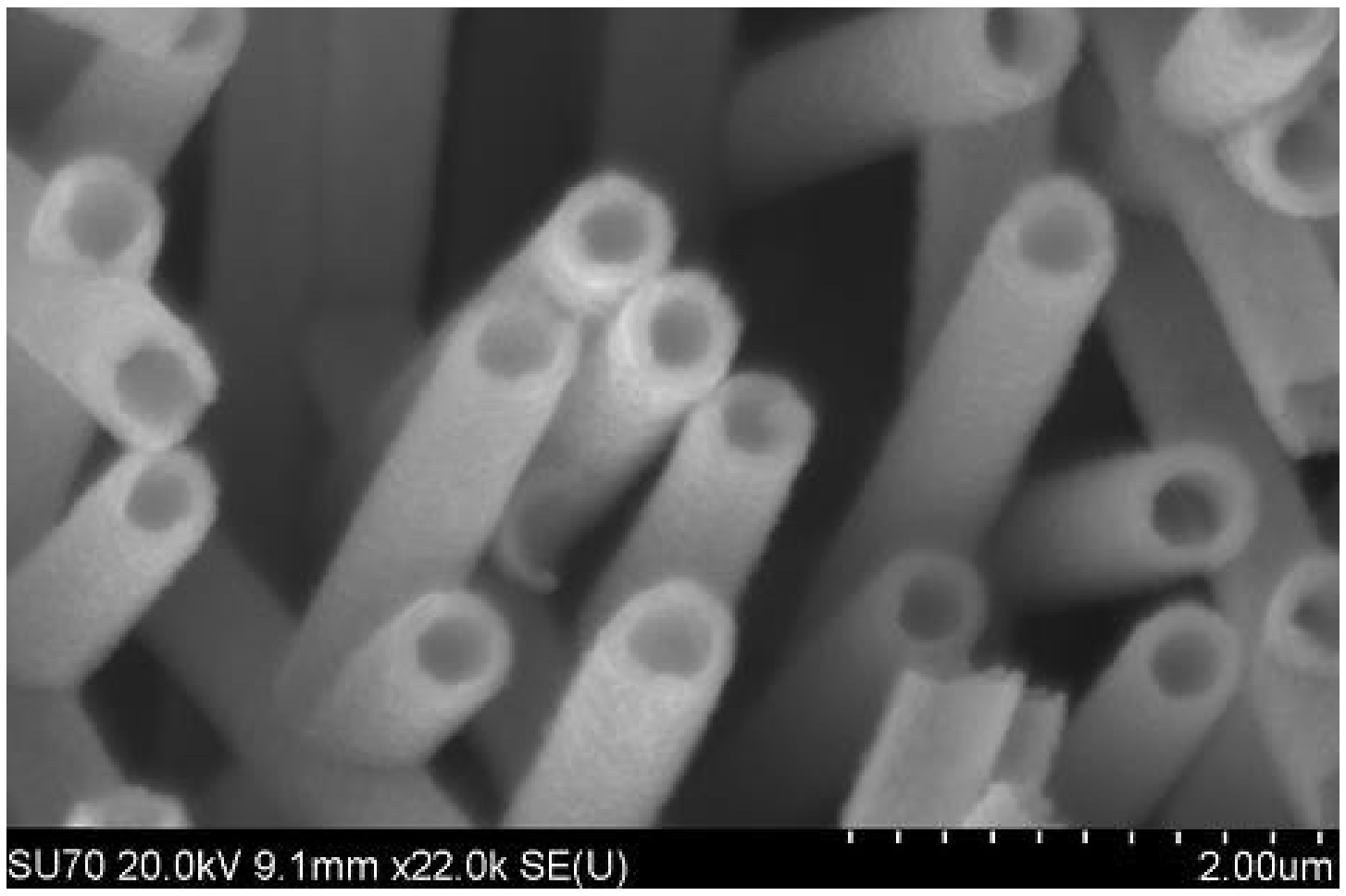

**Figure 1.** SEM image of electroless $Ni_{80}B_{20}$ nanotubes freed from the polycarbonate template (from [24]). Scale bar: 2 μm.

## 2.3. Magnetic measurements

All measurements were made at room temperature in a vibrating sample magnetometer (Lake Shore 7404), with the membrane plane containing the rotation axis, so that $\theta = 0°$ is the tube axis (membrane normal). Hysteresis loops were measured between ±5 kOe in 50 Oe steps with 0.5 s averaging, for $\theta = 0°$ to 90° in 5° steps, on all four samples. To check reproducibility, a second piece of each membrane was measured at 0° and 90° six months later (±4 kOe, 20 Oe steps). Isothermal remanence $M_r(H)$ and dc-demagnetization remanence $M_d(H)$ curves were measured at 0° and 90° from 0 to 1 kOe in 5 Oe steps, after ac demagnetization from 1.5 kOe, and combined as $\Delta m(H) = m_d(H) - [1 - 2m_r(H)]$ [25]. $m_d$ was normalized to the saturation remanence and $m_r$ to its value at 1 kOe after subtraction of the small residual remanence left by the ac demagnetization (2–12% of the saturation remanence). FORCs were measured at 0° and 90°. Each curve started from a positive field of 1 kOe (3 kOe for NT-2.5 at 90°); the reversal field $H_r$ was stepped by 25 Oe from 975 Oe down to −1 kOe (−2.1 kOe for NT-2.5 at 90°), and each curve was measured in 25 Oe steps back to the starting field. The distribution $\rho(H_r, H) = -½\, \partial^2 M/\partial H_r \partial H$ was computed by local second-order polynomial fitting with a smoothing factor SF = 2 [26], after extending each curve below $H_r$ with the constant value $M(H_r)$ [27], and is shown in the coordinates $H_c = (H - H_r)/2$ and $H_u = (H + H_r)/2$. At 1 kOe the arrays have reached 0.82–0.98 of the moment at 5 kOe, so the FORCs start from near-saturation; the reversible region close to $H_c = 0$ is affected by this choice, and the diagrams are discussed only for $H_c \geq 50$ Oe. All figures were produced from the raw data files.

## 2.4. Data treatment

No background was subtracted from the loops. The membrane is weakly diamagnetic, and the high-field slope of the loops comes mainly from the incomplete saturation of the tubes, particularly at 90°. $m_r$ is therefore given relative to the moment at 5 kOe; subtracting a diamagnetic slope of the size expected for the membrane changes $m_r$ by at most 0.05 and does not affect $H_c$. The moment at 5 kOe changes by 5–10% between 0° and 90°, owing to the incomplete perpendicular saturation and to the geometry of a flat, extended sample between the pickup coils.

The specific saturation magnetization $\sigma$ of the arrays, referred to the total mass of membrane plus tubes, was measured in [24] on weighed pieces: $\sigma$ = 4.5, 9.0, 11.4 and 12.9 emu $g^{-1}$ (±4%) for NT-2.5, NT-5, NT-10 and NT-20. With the densities of polycarbonate (1.20 g $cm^{-3}$) and amorphous $Ni_{80}B_{20}$ (≈ 8.0 g $cm^{-3}$), the porosity $P$ and the magnetic volume fraction $f$ of Table 1, the magnetization of the alloy is $M_0 = \sigma[1.20(1 - P) + 8.0f]/f$ (Table 3). The main uncertainty is in $f$, which relies on the nominal pore density and on the wall thickness.

# 3. Results

## 3.1. Hysteresis

All arrays show soft loops that approach saturation at 1.5–3 kOe (Fig. 2). In every sample the coercivity is higher perpendicular to the tubes than along them, and it decreases as the wall thickens: $H_c(0°)$ falls from 129 Oe for NT-2.5 to 114 Oe for NT-5 and 77–78 Oe for NT-10 and NT-20 (Table 2). The axial remanence decreases even more strongly, from 0.47 to 0.13, and the loops of the thick-walled arrays become sheared. The second set of pieces reproduces these trends, with coercivities within 10% and the same ordering of $m_r(0°)$ and $m_r(90°)$ in every sample.

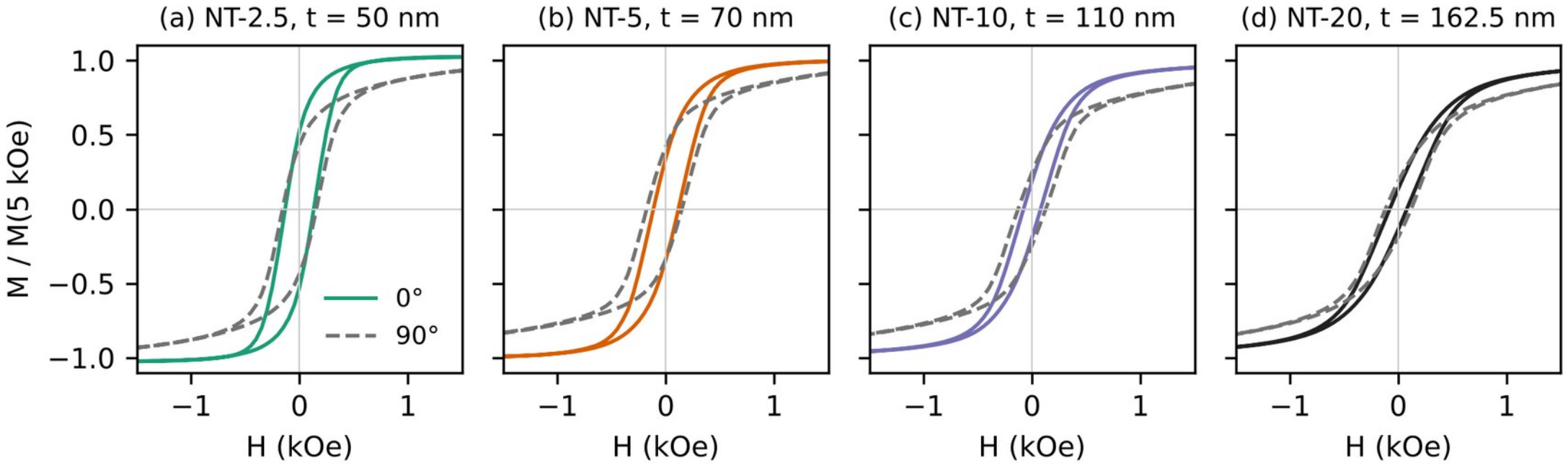

**Figure 2.** Hysteresis loops measured along (0°, solid) and perpendicular (90°, dashed) to the tube axis for (a) NT-2.5, (b) NT-5, (c) NT-10 and (d) NT-20, normalized to the moment at 5 kOe. Only the central ±1.5 kOe of the ±5 kOe loops is shown.

**Table 2.** Coercivity $H_c$ and relative remanence $m_r = M_r/M_s$ at different angles θ to the tube axis. All values from the 5°-step angular series.

| Sample | $t$ (nm) | $f$ | $H_c$ 0° (Oe) | $H_c$ 30° (Oe) | $H_c$ 60° (Oe) | $H_c$ 90° (Oe) | $m_r$ 0° | $m_r$ 90° |
|---|---|---|---|---|---|---|---|---|
| NT-2.5 | 50 | 0.09 | 129 | 133 | 143 | 154 | 0.47 | 0.40 |
| NT-5 | 70 | 0.12 | 114 | 125 | 148 | 159 | 0.32 | 0.35 |
| NT-10 | 110 | 0.16 | 77 | 90 | 112 | 124 | 0.18 | 0.24 |
| NT-20 | 162.5 | 0.20 | 78 | 90 | 106 | 113 | 0.13 | 0.18 |

## 3.2. Angular dependence of the coercivity

$H_c(\theta)$ increases monotonically from 0° to 90° in all four samples, without the maximum at intermediate angles that marks a transition to coherent rotation (Fig. 3a). The same behavior has been reported for electroless Ni–B and Ni–Fe–B tubes of the same geometry and attributed to vortex-wall reversal [15, 16]. The angular contrast grows with wall thickness: $H_c(90°)/H_c(0°)$ is 1.19, 1.40 and 1.60 for NT-2.5, NT-5 and NT-10, because the axial coercivity falls faster than the perpendicular one, and decreases slightly to 1.44 for NT-20, whose perpendicular coercivity is the lowest of the series. In NT-2.5 $H_c$ is nearly constant up to 25° and rises mostly above 45°, whereas in the thicker arrays it rises steadily from small angles.

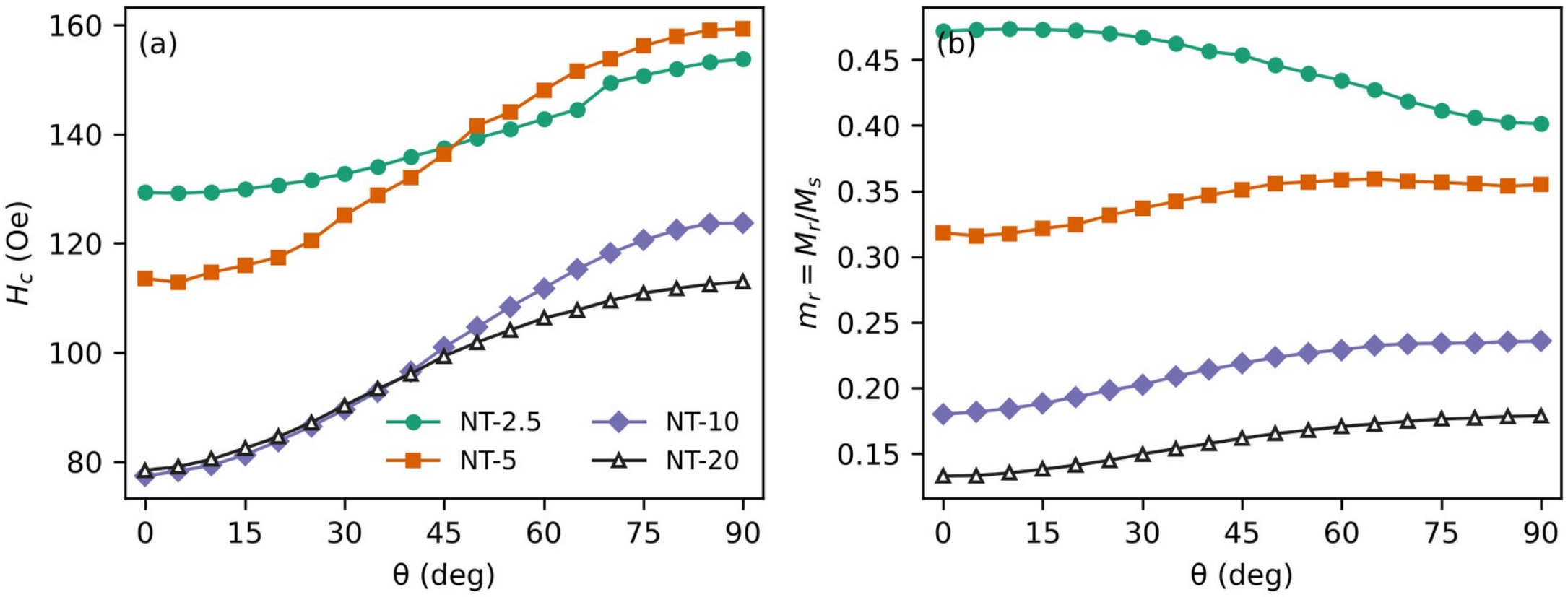

**Figure 3.** (a) Coercivity and (b) relative remanence as a function of the angle θ between field and tube axis, measured in 5° steps for the four arrays.

## 3.3. Remanence anisotropy

The remanence anisotropy reverses with wall thickness (Fig. 3b). In NT-2.5, $m_r(0°) = 0.47$ exceeds $m_r(90°) = 0.40$ and $m_r$ decreases monotonically with θ, so the tube axis is the effective easy direction, as expected from the shape of an isolated tube. Already in NT-5 the perpendicular remanence is the larger one (0.35 against 0.32), with a broad maximum near 60°, and in NT-10 and NT-20 $m_r$ increases monotonically from 0° to 90°. The crossover therefore occurs between $f = 0.09$ and 0.12, while the tube shape itself changes little.

## 3.4. ΔM curves

$\Delta M$ is negative over the whole field range for all samples and both directions (Fig. 4), which shows that demagnetizing, dipolar interactions dominate [25]. In NT-2.5 and NT-5 the minima lie at 1.2–1.7 $H_c$ in both directions and the perpendicular curve is the deeper one ($\Delta m_{min} = -0.40$ and −0.51, against −0.34 and −0.45 along the axis). In NT-10 and NT-20 the axial minimum moves to 2.2–2.4 $H_c$ and becomes the deeper one (−0.51 and −0.48), and $\Delta m$ is still −0.06 to −0.09 at 1 kOe, about 13 $H_c$; the perpendicular minimum stays at 1.3–1.7 $H_c$ and becomes shallower, down to −0.31 in NT-20. Interactions along the axis therefore strengthen and act up to larger reduced fields as the wall thickens.

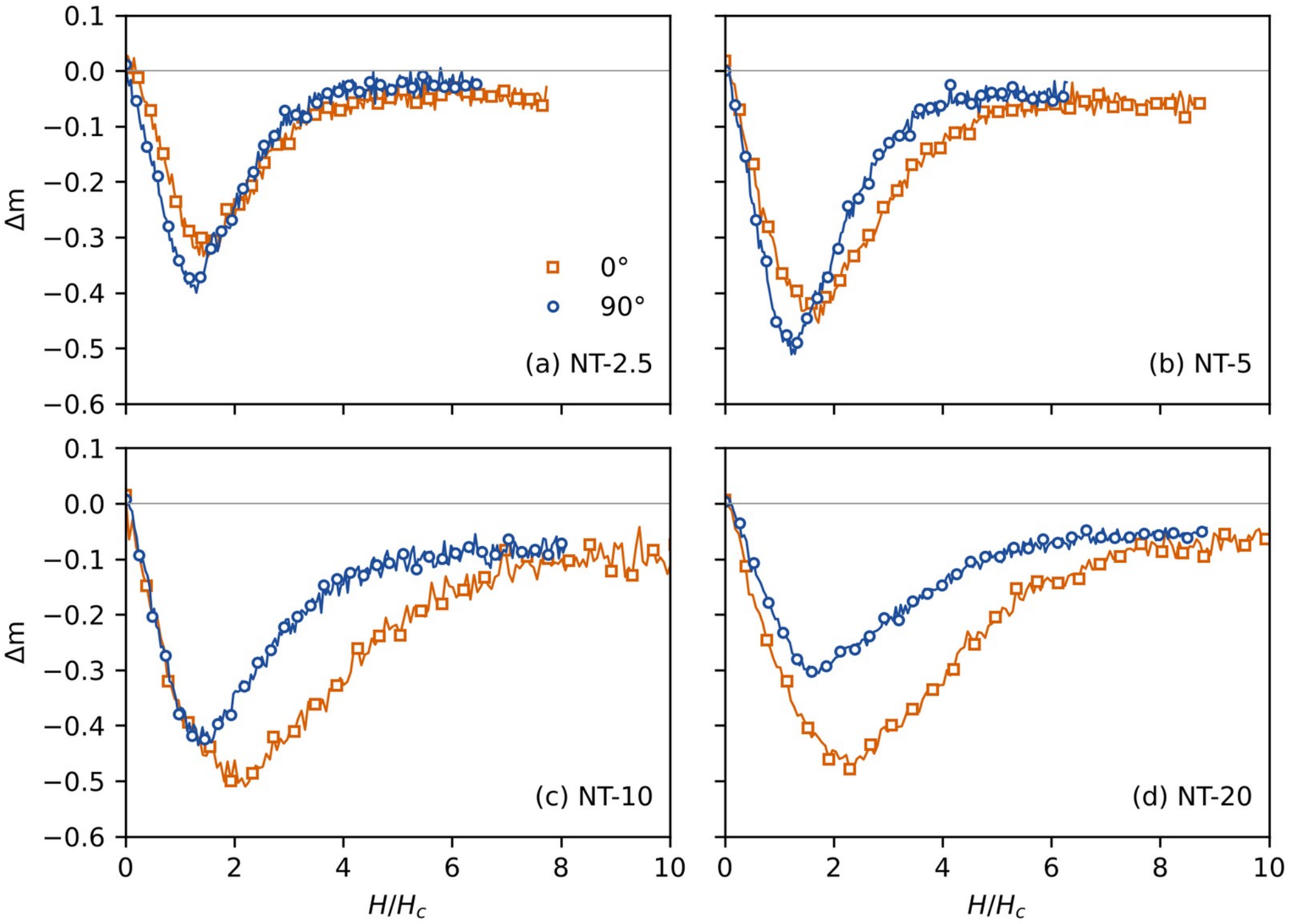

**Figure 4.** $\Delta m$ curves along (0°, squares) and perpendicular (90°, circles) to the tube axis for (a) NT-2.5, (b) NT-5, (c) NT-10 and (d) NT-20, as a function of $H/H_c$, with $H_c$ taken from Table 2 for the same direction. Symbols mark every sixth point.

## 3.5. FORC diagrams

For NT-2.5 the FORC distribution consists of a single irreversible peak centred at $H_u \approx 0$, at $H_c \approx 150$ Oe along the axis and 190 Oe perpendicular to it, with a full width at half maximum along $H_u$ of 100–125 Oe (Fig. 5). Its elongation along $H_c$, from about 50 to 250–290 Oe at half maximum, indicates a distribution of switching fields, as expected for reversal by nucleation and propagation of domain walls [26, 28]. As the wall thickens, the distributions spread along $H_u$: the half-maximum width grows to 175–225 Oe along the axis and 150–260 Oe perpendicular to it. Along the axis, the weight moves to lower $H_c$ and in NT-10 and NT-20 accumulates at the low-$H_c$ edge of the analysed region, consistent with the lower and sheared axial loops. Perpendicular to the axis, NT-5 and NT-10 keep a well-defined peak at $H_c \approx 150$–190 Oe, whereas NT-20 shows, besides a central ridge at $H_u \approx 0$, two lobes at $H_u \approx \pm 150$ Oe and $H_c \approx 90$ Oe, which indicates regions of the array with different local interaction fields. In all diagrams the negative regions are weak and the weighted mean of $H_u$ is within +10 Oe of zero, below the 25 Oe field step, so no net shift of the distributions along $H_u$ can be resolved.

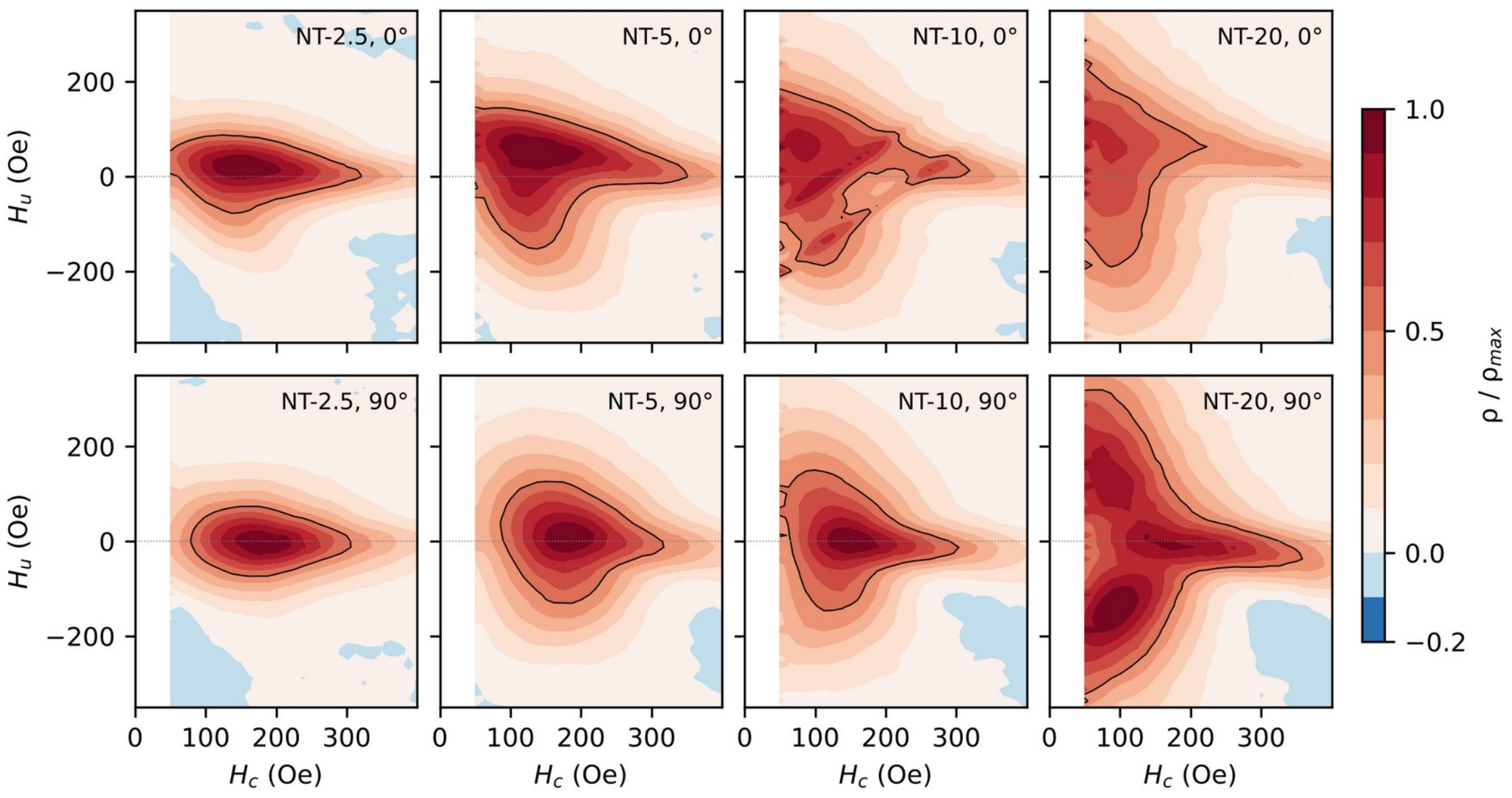

**Figure 5.** FORC diagrams of the four arrays measured along (0°, top row) and perpendicular (90°, bottom row) to the tube axis, normalized to their maximum in the region $H_c \geq 40$ Oe. The black line is the half-maximum contour.

# 4. Discussion

## 4.1. Ideal nucleation cannot account for the coercivity

For a long isolated tube, the analytical model of Escrig *et al.* [6] gives the axial demagnetizing factor

$$N_z = [2R/L(1 - \beta^2)] \int_0^\infty [J_1(q) - \beta J_1(\beta q)]^2 (1 - e^{-qL/R}) \, dq/q^2 \quad (1)$$

and, for the vortex mode, an axial nucleation field

$$H_n^V(0°) = (M_0/2)(a - N_z), \; a = \alpha(\beta) L_{ex}^2/R^2, \; L_{ex} = (2A/\mu_0 M_0^2)^{1/2} \quad (2)$$

where $\alpha(\beta)$ is the geometric factor of the curling mode, equal to $1.08\pi$ for $\beta \rightarrow 0$ [6]. For our tubes, numerical integration of Eq. (1) gives $N_z$ = 0.004–0.008. The magnetization obtained from the specific magnetization of the arrays (Section 2.4, Table 3) is $M_0 \approx$ 143–164 kA $m^{-1}$ for NT-5 to NT-20 and 83 kA $m^{-1}$ for NT-2.5. The values of the thicker walls agree with the composition dependence measured for these deposits: $Ni_{86}B_{14}$ retains 60% of the specific magnetization of Ni, and $Ni_{59}B_{41}$ is practically non-magnetic [15], which places $Ni_{80}B_{20}$ at about 0.30–0.45 $M_s$(Ni), i.e. 145–220 kA $m^{-1}$. With $A = 2 \times 10^{-12}$ J $m^{-1}$, $L_{ex}$ = 11–22 nm and $a$ = 0.010–0.039 for $\alpha = 1.08\pi$. Equation (2) then predicts an axial coercivity of 4–6 Oe for NT-5 to NT-20 and about 17 Oe for NT-2.5 (Table 3), an order of magnitude below the measured 77–129 Oe.

When $a \gg N_z$, Eq. (2) reduces to $H_c(0°) \approx \alpha A/(\mu_0 M_0 R^2)$, which is inversely proportional to $M_0$. A fit of $H_c(\theta)$ with $M_0$ as a free parameter can therefore reproduce the measured coercivity only by lowering $M_0$; this is why the fits in [24] required $M_0$ = 0.05–0.22 $M_s$(Ni), whereas the measured values are 0.17–0.34 $M_s$(Ni). The fitted values are therefore fitting artifacts, not the magnetization of the alloy. The angular shape of $H_c(\theta)$ is compatible with vortex-like reversal, but its magnitude is set by a different, extrinsic process.

The trend with wall thickness supports this conclusion. Micromagnetic and analytical calculations for isolated tubes of large radius predict that the coercivity decreases as the wall becomes thinner [10]. Our tubes show the opposite: the thinnest walls are the hardest.

**Table 3.** Specific saturation magnetization $\sigma$ of the arrays (membrane plus tubes, from [24]), magnetization $M_0$ of the alloy, exchange length $L_{ex}$, vortex nucleation field $H_n^V(0°)$ of an isolated tube from Eq. (2), mean interaction field $H_{int} = 2\pi M_0 f$, and its ratio to the axial coercivity.

| Sample | $\sigma$ (emu $g^{-1}$) | $M_0$ (kA $m^{-1}$) | $L_{ex}$ (nm) | $H_n^V(0°)$ (Oe) | $H_{int}$ (Oe) | $H_{int}/H_c(0°)$ |
|---|---|---|---|---|---|---|
| NT-2.5 | 4.5 | 83 | 22 | 17 | 47 | 0.4 |
| NT-5 | 9.0 | 143 | 12 | 6 | 108 | 0.9 |
| NT-10 | 11.4 | 158 | 11 | 5 | 159 | 2.1 |
| NT-20 | 12.9 | 164 | 11 | 4 | 206 | 2.6 |

## 4.2. Pinning-controlled reversal in a two-phase wall

Ni-rich crystallites of about 25 nm are embedded in the amorphous matrix. In amorphous alloys with a dilute crystalline phase, weakly coupled grains act as pinning centres and raise the coercivity, while a larger crystalline fraction softens the material through exchange coupling [29, 30]. Pinning-type reversal has also been reported for electroless Ni–Cu–B nanotubes [17], and both the phase-segregated structure of electroless Ni–B [20] and the coexistence of superparamagnetic and ferromagnetic contributions [19] point to strong chemical and magnetic inhomogeneity on the scale of tens of nanometres. In this picture, the coercivity is the field needed to depin a reversed domain from the crystallites. In the 50 nm wall, crystallites of 25 nm occupy a large fraction of the wall cross-section, so a propagating wall cannot avoid them; this is consistent with the highest and nearly isotropic coercivity of NT-2.5, $H_c(90°)/H_c(0°) = 1.19$. Isolated electroless Ni–B tubes with walls of similar thickness, grown in mica, have coercivities of only 2–11 Oe [20, 21]. Since dipolar interactions lower rather than raise the coercivity of our arrays (Section 4.3), the much higher values measured here are not an intrinsic property of amorphous Ni–B but depend on the microstructure of the deposit, i.e. on the pinning sites it contains.

## 4.3. Dipolar interactions assist reversal and reverse the remanence anisotropy

In a mean-field description of nanowire arrays, the average interaction field along the axis is $\alpha_z = 2\pi M_s P$, and the widths of the FORC interaction and coercivity distributions scale linearly with it [31]. For tubes, the moment per unit area of the array is proportional to $f = P(1 - \beta^2)$, so the corresponding field is $H_{int} \approx 2\pi M_0 f$. With the measured $M_0$, $H_{int} \approx 47$, 108, 159 and 206 Oe for NT-2.5, NT-5, NT-10 and NT-20 (Table 3). The interaction field thus grows by a factor of four across the series, both because $f$ doubles and because $M_0$ increases, and the ratio $H_{int}/H_c(0°)$ rises from 0.4 to 2.6. It is close to one in NT-5, which is where the remanence anisotropy reverses.

Three observations agree with this growth. First, the axial coercivity decreases with $t$: a demagnetizing interaction field lowers the field needed to reverse a tube once its neighbours have switched, as calculated for arrays of oxide nanotubes [11]. Second, the axial $\Delta m$ lobe and the FORC distributions widen along $H_u$ with $t$, as expected from the linear scaling of the distribution widths with the mean field [31]. Third, the axial remanence falls from 0.47 to 0.13, because once $H_{int}$ exceeds the coercivity the demagnetizing field partially demagnetizes the array at zero field.

The reversal of the remanence anisotropy requires an additional ingredient. In mean field, the effective axial anisotropy of an array of long cylinders is reduced as $2\pi M_0(1 - 3f)$ and changes sign only at $f = 1/3$ [14, 32], while the axial preference is lost here at $f \approx 0.1$. The remanent state is thus not a uniformly rotated one. Interactions favour antiparallel arrangements of neighbouring tubes, which lower the axial remanence, and flux-closure (azimuthal) configurations, whose stability increases with wall thickness in electroless NiCo–B tubes [22], add remanence perpendicular to the axis. Because the surface film was removed before the measurements, it does not contribute to the perpendicular remanence.

The increase of $M_0$ with deposition time is concentrated between NT-2.5 and NT-5; above 5 min $M_0$ changes by less than 15%. A lower effective magnetization of the thinnest walls is expected if the first nanometres deposited on the Pd–Sn seeds are richer in B, or less magnetic, than the rest of the wall, as a change of the B content during growth would imply [15], or if the wall thickness of NT-2.5 is overestimated; with the present data we cannot separate these two contributions. Either way, the moment per unit area of the array grows faster than $f$, which strengthens the interaction effects discussed above.

### 4.4. Comparison with crystalline nanotube arrays

In Co nanotube arrays the FORC distributions depend strongly on the orientation of the field, reflecting magnetocrystalline as well as shape anisotropy [9, 33]. Here, in amorphous Ni–B with negligible magnetocrystalline anisotropy, the main change across the series is the spread along $H_u$, which follows the growth of $H_{int}$ in both directions, and the shift of the axial distribution to low $H_c$ once $H_{int}$ exceeds the coercivity. Kumar *et al.* [13] studied crystalline NiCo nanotubes in track-etched polycarbonate membranes with almost the geometry of NT-2.5 (outer diameter ≈ 470 nm, wall ≈ 47 nm, length ≈ 20 μm); they found vortex states at the tube ends, curling nucleation at 400–600 Oe and a FORC interaction distribution displaced by only about 8 Oe, which they attributed to the mean dipolar field. The small displacements found here, +5 to +10 Oe, are consistent with that result. In arrays of magnetite nanotubes, García *et al.* [12] found a FORC distribution concentrated along $H_c$, typical of weakly interacting elements. Our series shows that this is not a general property of tube arrays: as $f$ and $M_0$ grow with wall thickness, the interaction field of the array exceeds the coercivity and dominates the shape of the loops and FORC diagrams. Recent FORC studies of nanowire arrays likewise show that interactions, rather than the single-object reversal mode, dominate the distributions when the packing fraction is high [31, 34].

## 5. Conclusions

In arrays of amorphous $Ni_{80}B_{20}$ nanotubes with a fixed outer diameter of 400 nm, increasing the wall thickness from 50 to 162 nm lowers the axial coercivity from 129 to about 78 Oe and the axial remanence from 0.47 to 0.13, and reverses the remanence anisotropy between magnetic volume fractions of 0.09 and 0.12. The angular dependence of the coercivity has the shape expected for vortex-wall reversal, but its magnitude is an order of magnitude above the ideal nucleation field of an isolated tube; reversal is controlled by pinning at Ni-rich crystallites, which is strongest in the thinnest walls. ΔM curves and FORC diagrams show demagnetizing interactions whose mean field, estimated from the measured pore density and specific magnetization, grows from about 50 to about 210 Oe, exceeds the axial coercivity from $t$ = 70 nm on, and assists reversal in the thick-walled arrays. Wall thickness is therefore a single geometric parameter that sets both the pinning-controlled coercivity and the interaction field of template-grown magnetic nanotubes, and single-tube models can be applied to such arrays only when both effects are taken into account.

# Acknowledgements

K.M.R. and D.R.C. gratefully acknowledge financial support from the Brazilian funding agencies CAPES, CNPq, and FAPESP. F.M.F. Rhen and D. Richardson gratefully acknowledge financial support from the Irish Research Council under Grant No. RS/2011/270 and Science Foundation Ireland under Grant No. 12/IP/1692.

# CRediT authorship contribution statement

K. M. Rey: Investigation, Formal analysis, Writing – original draft. D. Richardson: Investigation, Resources. F. M. F. Rhen: Resources, Supervision, Writing – review & editing. D. R. Cornejo: Conceptualization, Methodology, Formal analysis, Supervision, Writing – original draft, Writing – review & editing.

# Declaration of competing interest

The authors declare that they have no known competing financial interests or personal relationships that could have appeared to influence the work reported in this paper.

# Data availability

The data that support the findings of this study are available from the corresponding author upon reasonable request.